# *plspy*: An Open-Source Python Implementation of Partial Least Squares

**Leanne Rokos[1], Noah Frazier-Logue[1], Justin Wang[1,2], Kelly Shen[1], Anthony R. McIntosh[1,2]**

[1] *Institute for Neuroscience and Neurotechnology, Simon Fraser University, Burnaby, BC, Canada*
[2] *Department of Biomedical Physiology and Kinesiology, Simon Fraser University, Burnaby, BC, Canada*

**Corresponding Author:** Anthony R. McIntosh, randy_mcintosh@sfu.ca

## Abstract

Partial least squares (PLS) is a multivariate statistical framework widely used to investigate relationships between high-dimensional data sets, including neuroimaging data. Despite its broad application, the implementation of PLS has historically been distributed across specialized software packages, limiting accessibility, reproducibility, and integration with modern scientific workflows. Here, we present *plspy*, an open-source Python implementation of partial least squares designed to provide an interoperable framework for reproducible analyses. In addition to core PLS functionality and standard tests of statistical significance and reliability, *plspy* supports split-half resampling approaches to evaluate whether the patterns and magnitude of identified latent variables are reproducible across different samples of the data. We demonstrate these approaches using high-dimensional simulated data and introduce a heuristic framework for jointly interpreting significance, pattern stability, magnitude generalization, and parameter precision. The approaches provide a structured approach to evaluating PLS findings beyond statistical significance alone. *plspy* is openly available and provides an accessible, extensible Python-based package for multivariate analysis.

## 1. Introduction

The proliferation of large-scale data sets has been accompanied by a growing interest in multivariate statistical methods to extract complicated patterns that relate data features. In the neuroimaging domain, data sets such as the UK Biobank (Sudlow et al., 2015), IMAGEN and ENIGMA (Schumann et al., 2010; Thompson et al., 2014), and Human Connectome Project (Van Essen et al., 2013) provide a formidable challenge due to the diversity of their data, spanning genetic, demographic, and various phenotypic measures and neuroimaging data on brain structure and function. One goal for these initiatives is to identify how one set of data features predicts or explains another set of data features - for example, understanding how brain structure relates to lifestyle and cognitive measures. While univariate methods can be used for a general first impression, they are typically underpowered and cannot take advantage of the added sensitivity of extracting combinations of variables that link data sets (R. J. Harris, 1975; Mardia et al., 1979). A distributed pattern of brain activity may be correlated with a battery of neuropsychological measures but not easily discernible when each brain area or neuropsychological measure is considered alone. These combinations of variables are generally referred to as Latent Variables (LV), reflecting the fact that they represent a dimension in the data that is inferred from a collection of measures (e.g., ‘memory’ is inferred from a collection of memory tests; the default mode network is inferred from a composite of core regions).

The earliest multivariate method focused on the extraction of LVs relating two data blocks was canonical correlation analysis (CCA). Introduced by Hotelling (1936), the technique extracts LVs that maximize the correlation between data blocks $X$ and $Y$. Each LV contains weights for variables within block that indicate the relative contribution of each to the LV. In the most basic form, the LVs are mutually orthogonal, with each accounting for successively less of the correlation between data sets. The weights for the variables within each LV are adjusted for the mutual intra-block correlations, thus indicating the unique contribution each variable makes to a given LV. In this way, CCA minimizes redundancy across variables within blocks.

A more recent method called Partial Least Squares (PLS) has a similar goal to CCA in deriving LVs that reflect the relationship between two data blocks. The original version of the method was developed by Wold (1966), with links to multi-table forms of Tucker (1958). There have been two popular versions, PLS Regression (PLS-R) and PLS Correlation (PLS-C), where PLS-R is focused primarily on directed predictions of $X$ on $Y$, while PLS-C is non-directed and most similar to CCA (Krishnan et al., 2011). PLS-C optimizes the covariance between data tables, extracting mutually orthogonal LVs that account for maximum covariance. The weights for a variable within each LV reflect the contribution of the variable to the LV *without* adjusting for the mutual intra-block correlations, which is an essential difference from CCA. Consequently, PLS-C is more robust against rank deficient or collinear data sets.

PLS has become a widely used tool in neuroimaging research due to its ability to handle high-dimensional and collinear data (Krishnan et al., 2011; McIntosh et al., 1996; McIntosh & Lobaugh, 2004). PLS has served as a tool for reducing data dimensionality and effectively identifying robust brain-behaviour relationships (McIntosh et al., 2008; Neudorf et al., 2025; L. Rokos et al., 2025). While current practices often include permutation testing to assess statistical significance and bootstrap resampling to evaluate reliability, they rarely address the stability of results across sample splits. This is a critical gap, particularly in light of growing concerns about the replicability of findings with complex, high-dimensional neuroimaging data (Danyluik et al., 2025). Furthermore, the PLS MATLAB package, developed for neuroimaging applications (McIntosh & Lobaugh, 2004), requires proprietary licenses that restrict accessibility.

We present a new, open-source Python-based implementation of PLS, *plspy* (https://github.com/McIntosh-Lab/plspy) to address these limitations. In addition to implementing core PLS MATLAB functionality (https://github.com/McIntosh-Lab/PLS), *plspy* introduces new features to assess the reproducibility of parametric estimates across subsampling and a train-test approach. We provide two options: (1) a split-half train-test assessment, which tests whether LV patterns derived from one random half of the data (train) produce similarly strong relationships when applied to the held-out half (test), and (2) an LV reproducibility assessment, which assesses the stability of LV patterns between random halves of the sample. These additions allow researchers to evaluate the stability of the PLS decomposition in addition to the previously supported tests of statistical significance and reliability (Nakua et al., 2024). Notably, the developed forms of resampling can also be easily adapted for other analyses. By leveraging Python’s free and widely adopted ecosystem, *plspy* also aligns with open science FAIR (Findable, Accessible, Interoperable, and Reusable) principles and integrates easily with existing tools for data handling and visualization.

Here, we provide an overview of the theory behind PLS, including a detailed comparison with CCA. Next, we outline the architecture of the Python-based implementation, *plspy*, highlighting the newly integrated split-half resampling feature for evaluating reproducibility. In the final section, we demonstrate the functionality of *plspy* using simulated data with many variables in one block. The simulated data reflect scenarios common in Big Data (i.e., high-dimensional data), such as those found in neuroimaging or genetic data sets. The example underscores the importance of incorporating reproducibility assessments into PLS analyses. Overall, this work offers an accessible and comprehensive framework for conducting multivariate analyses in neuroimaging and related fields.

## 2. PLS Theory & Comparison to CCA

CCA is one of the most general forms of multivariate analysis and is the core of the General Linear Model (GLM; R.J. Harris, 1975). Let us assume there are two data blocks in matrices $X$ and $Y$, where both conform to a multivariate normal distribution. The rows of these matrices have $n$ observations and columns of $p$ variables for $X$ and $q$ variables for $Y$.

The calculation for the correlation matrices:

$$1)\ R_{xx} = (X^t * X) * (n - 1)^{-1}$$

$$2)\ R_{yy} = (Y^t * Y) * (n - 1)^{-1}$$

Where matrices $X$ and $Y$ are centered and scaled by their column-wise standard deviation (i.e., $z$-score transform). Superscript “$t$” is matrix transpose, and “-1” is the matrix inverse, and “*” is matrix multiplication.

The cross-block correlation matrices $R_{xy}$ and $R_{yx}$:

$$3)\ R_{xy} = (X^t * Y) * (n - 1)^{-1}$$

$$4)\ R_{yx} = (Y^t * X) * (n - 1)^{-1}$$

One implicit assumption is that $X$ and $Y$ contain some underlying relationships among variables such that the correlation matrices $R_{xx}$ and $R_{yy}$ are not identity. The second more explicit assumption is that the cross-block correlation $R_{xy}$ exists (has non-zero elements) and is the focus of the statistical test.

For CCA, before the decomposition of the cross-block matrix is done, it is adjusted for the within-block correlations:

$$5)\ \Omega = {R_{xx}}^{-0.5t} * R_{xy} * {R_{yy}}^{-0.5t}$$

Most often, $\Omega$ is used for singular value decomposition (SVD):

$$6)\ [U, S, V] = SVD(\Omega)$$

Where:

$$7)\ \Omega = U * S * V^t$$

and

8) $U^t * U = I, V^t * V = I$

Where “$I$” indicates an identity matrix.

The diagonal matrix $S$ contains singular values that are the canonical correlations for each LV. Matrices $U$ and $V$ contain the singular vectors corresponding to the weights for each variable in $X$ and $Y$, respectively. The first columns of each have the weights for the first LV, with the corresponding first element of $S$ having the canonical correlation for that LV. Subsequent LVs will have lower canonical correlations, accounting for increasingly less of $\Omega$. (Note that $\Omega$ is sometimes calculated as: ${R_{xx}}^{-1t} * R_{xy} * {R_{yy}}^{-1t} * R_{yx}$. In this case, the singular values of the decomposition are the squared canonical correlation).

For PLS, the main difference is that the decomposition is performed on $R_{xy}$ directly without adjustment:

9) $[U, S, V] = SVD(R_{xy})$

In this case, the singular values in matrix $S$ are the covariances rather than the correlation, even though $R_{xy}$ may contain correlations. This is because the scaling of $R_{xy}$ for CCA is equivalent to scaling that happens in the conversion of covariance to a correlation.

To illustrate, consider if $X$ and $Y$ here are vectors that are mean-centered only, the covariance $Cxy$ is:

10) $C_{xy} = X^t * Y * (n - 1)^{-1}$

And respective covariances of $X$ and $Y$ alone (i.e., variance)

11) $C_{xx} = X^t * X * (n - 1)^{-1}$

12) $C_{yy} = Y^t * Y * (n - 1)^{-1}$

And the correlation $R_{xy}$

13) $R_{xy} = {C_{xx}}^{-0.5} * C_{xy} * {C_{yy}}^{-0.5}$

This is similar to the calculation done for $\Omega$ in equation 5. Hence, a correlation coefficient is a scaled covariance. This reinforces the point that CCA optimizes the correlation between $X$ and $Y$, whereas PLS optimizes the covariance because of the differences in scaling the cross-block matrix rather than the contents within.

A second and important point is that the cross-block scaling limits the data structure that CCA can handle. If either $R_{xx}$ or $R_{yy}$ are rank deficient, the calculation in equation 5 is impossible. In a less severe case, when there are high correlations among variables within $X$ or $Y$, the scaling in equation 5 will alter $R_{xy}$ so that the CCA and PLS results will diverge. The issue with high within-block correlations for CCA is ubiquitous with GLM approaches to statistical analyses where parameter estimation for a given variable is typically adjusted to reflect their unique contribution over and above the variance shared with other variables. Whether this is the desired outcome depends on the investigator's theoretical orientation. We have previously demonstrated the challenge of within-block correlations, sample sizes, and the influence of pre-analysis principal component analysis (McIntosh, 2021; Nakua et al., 2024).

Having outlined the theoretical foundation of PLS and its distinctions from CCA, we now turn to its implementation in Python.

## 3. PLS Python Implementation

*plspy* is a lightweight, modular Python package designed for Partial Least Squares Correlation analyses. The package is freely available on GitHub (https://github.com/McIntosh-Lab/plspy), with documentation and usage examples. We briefly present the various PLS variants supported by *plspy* and outline the required input data structure. We also describe the key architectural features of the package, including a novel split-half resampling approach designed to address concerns about the reproducibility of results. This method can be applied alongside conventional assessments of significance (permutation testing) and reliability (bootstrap resampling).

### 3.1 PLS Variants

A brief overview of each option supported by *plspy* is outlined below and in Figure 1. For a more detailed description of the theory behind each variant, we refer readers to Krishnan et al. (2011).

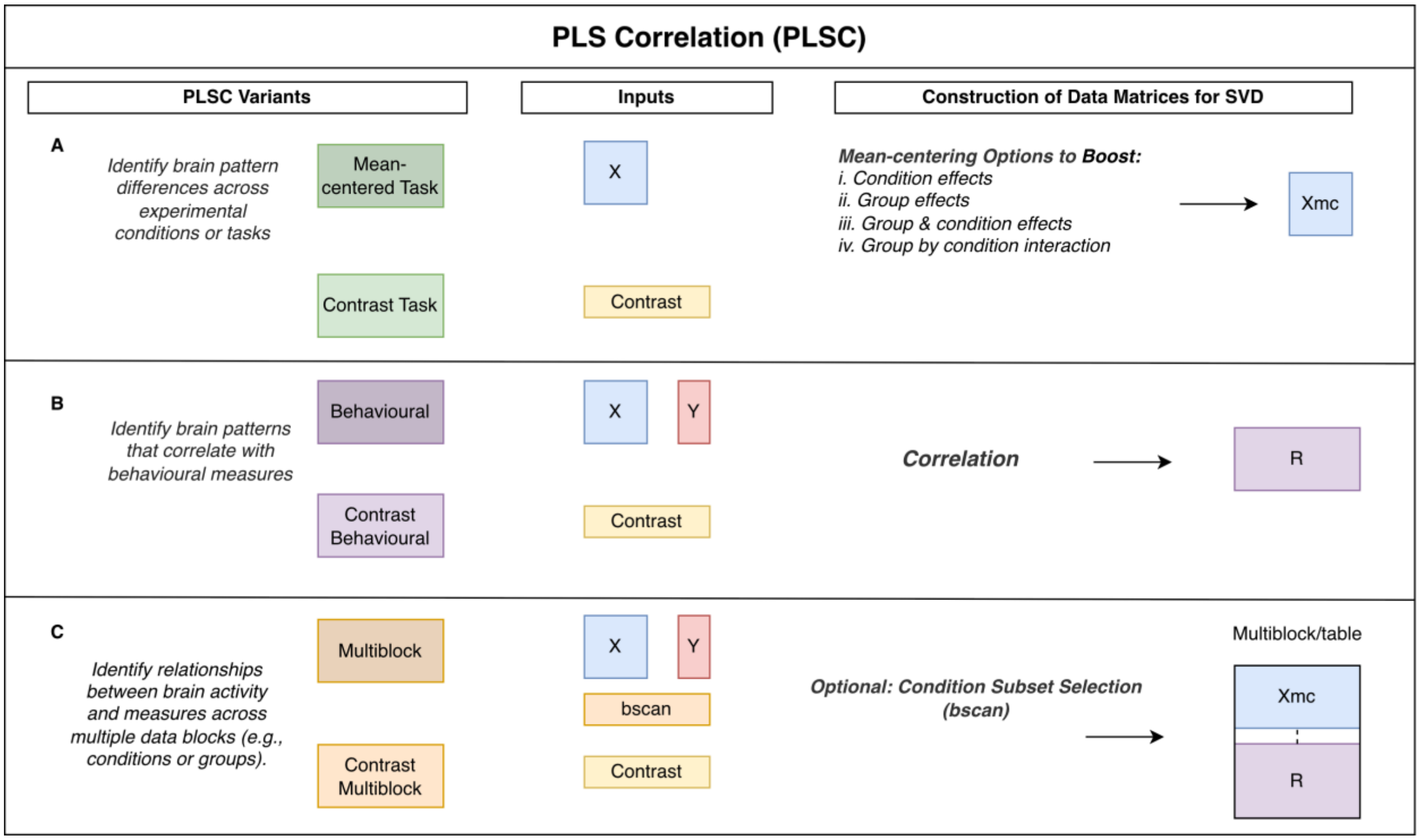

**Figure 1.** Partial Least Squares Correlation Variants**.** Overview of the PLS variants implemented in *plspy*, including task, behavioural, and multiblock PLS, each with a corresponding contrast variant. The respective inputs and construction of the data matrices used for singular value decomposition (SVD) are illustrated.

### *3.1.1 Task PLS*

Task PLS is used to analyze differences in brain metrics or patterns across experimental conditions or tasks. The *mean-centered* task PLS variant is conceptually similar to discriminant analysis, as different mean-centering approaches can be applied to emphasize condition effects, group effects, or their interaction. *plspy* supports four mean-centering approaches, described in detail in Section 3.2.2 and outlined in Figure 1 above.

### *3.1.2 Behavioural PLS*

Behavioural PLS (bPLS) is used to analyze the relationship between two data matrices, $X$ (e.g., brain metrics) and $Y$ (e.g., behavioural data). The SVD is conducted on the correlation matrix computed between the two matrices.

### *3.1.3 Multiblock PLS*

Multiblock PLS (or multi-table PLS) allows users to integrate multiple PLS variants within the same analysis framework, such as both task and bPLS analyses. The “bscan” option allows users to specify subsets of conditions within the behavioural block to support focused analyses on conditions of interest.

### *3.1.4 Contrast PLS Options*

In addition to the three previously discussed PLS variants (i.e., Task PLS, Behavioural PLS, and Multiblock PLS), there are corresponding contrast versions. By applying contrast vectors (i.e., predefined weights that represent specific experimental hypotheses), contrast PLS analyses isolate patterns related to these targeted differences.

## 3.2 Software Architecture

The *plspy* architecture for each analysis consists of several core steps: data input, matrix reconstruction, singular value decomposition, and statistical evaluation. The statistical evaluation encompasses permutation testing to determine significance, bootstrapping to assess reliability, and split-half resampling to evaluate reproducibility. Finally, a visualization module supports the interpretation of results by generating customizable plots that can display the singular values, latent variables, saliences, and scores for each type of PLS analysis. The overall software architecture is also visualized in Figure 2.

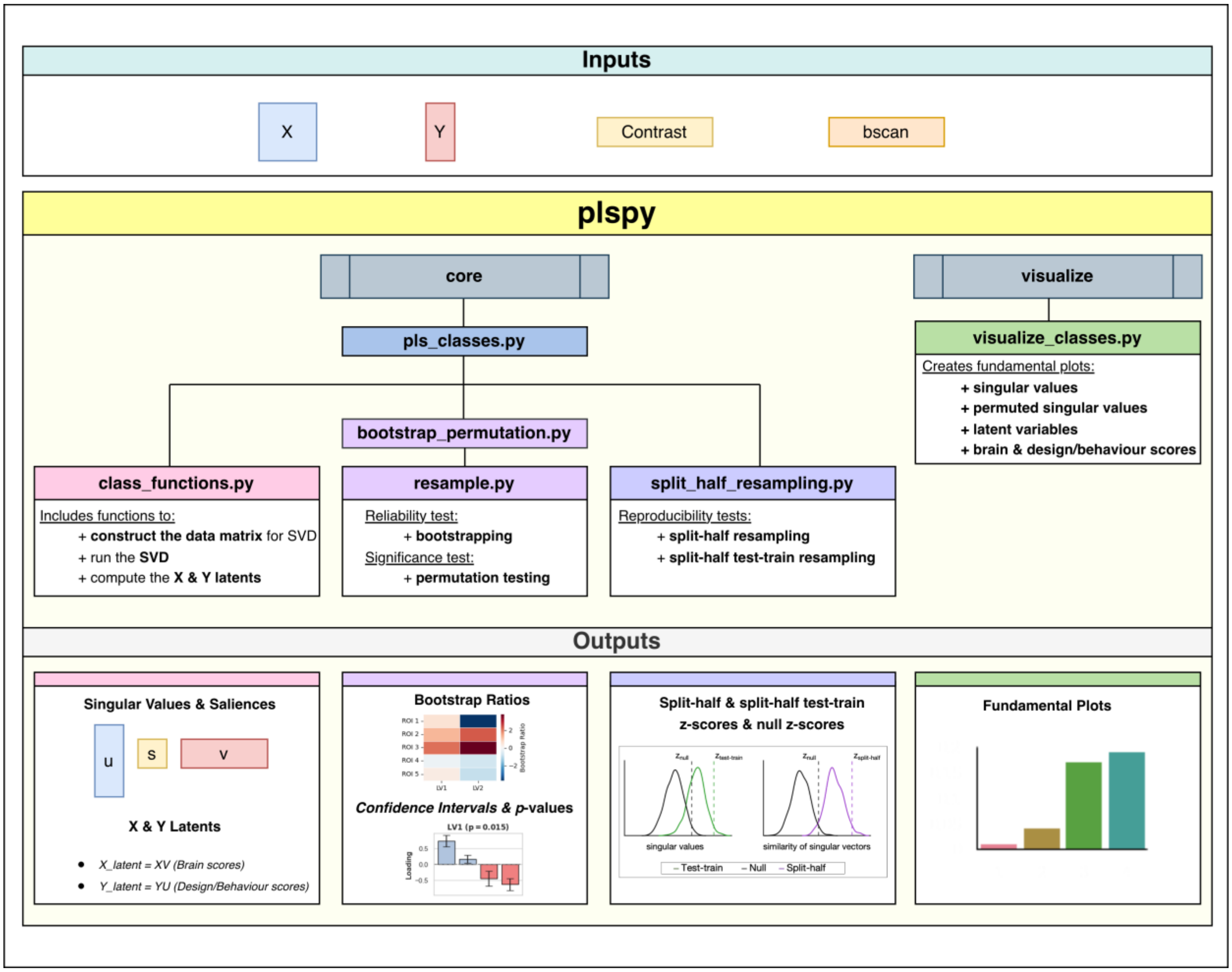

**Figure 2.** Overall *plspy* Software Architecture. Diagram illustrating the package inputs (X and Y data matrices, optional contrasts, and bscan settings), the core analysis and visualization modules, and resulting outputs. The core modules include data matrix preparation, singular value decomposition (SVD), and resampling procedures, including bootstrapping, permutation testing, and split-half resampling. The visualization module provides functionality for generating plots of the analysis results.

### 3.2.1 Input Data Structure

The data for all PLS variants should be organized by stacking data corresponding to each condition nested within each group, ensuring that subjects are consistently ordered across conditions (Figure 3). Task PLS does not require a separate $Y$ input, as condition and group information are implicitly captured by the organization of the input data (effectively serving as a contrast-coded design matrix). For bPLS and multiblock PLS, the $Y$ matrix should mirror the structure of $X$ to ensure proper alignment of the data across subjects and conditions. The “bscan” option for multiblock PLS is a vector indicating the conditions that have behaviour measures. Lastly, for all contrast PLS options, the specified contrast information should be an effects-coded vector with the chosen contrast of interest.

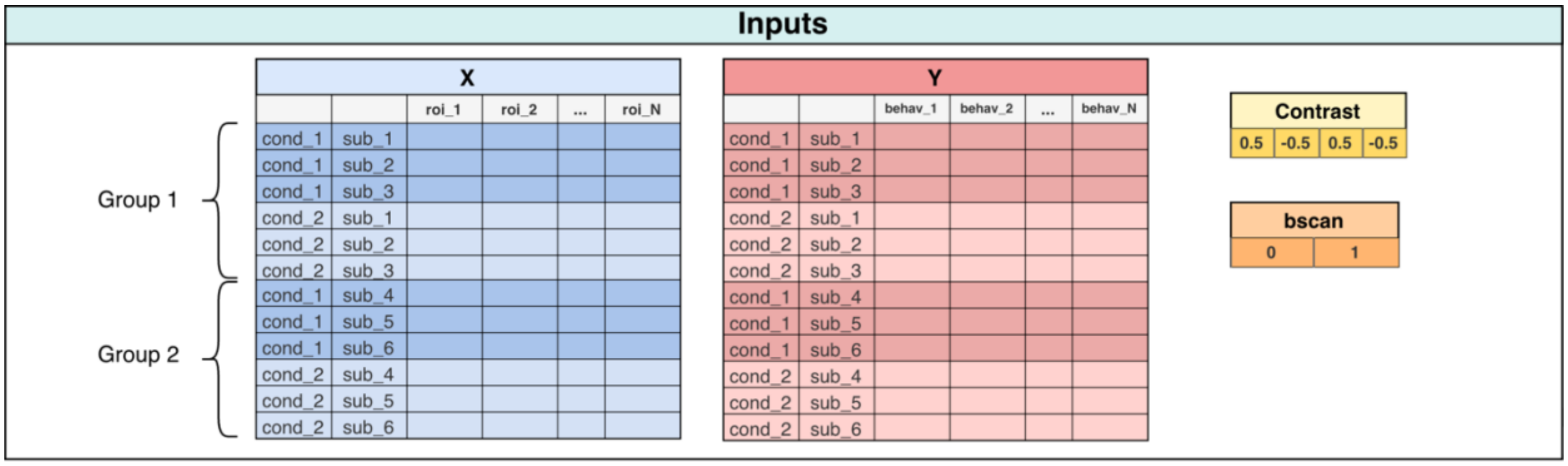

**Figure 3.** Input Matrices Example Structure. Schematic illustrating the organization and alignment of X and Y data matrices across conditions and groups, including the optional bscan setting and contrast specifications. behav = behaviour, cond = condition, roi = region of interest, sub = subject.

### 3.2.2 Matrix Construction

Following input of the data, the next step involves computing the cross-block matrix on which the decomposition is performed. The nature of this matrix depends on the PLS variant selected.

In mean-centered task PLS, the condition-by-feature matrix is mean-centered according to the user’s selected option. By default, mean-centered task PLS removes group means from condition means within each group. This boosts condition effects and interactions between condition and group by removing the group main effect. The approach is particularly useful when focusing on differences between conditions, such as different tasks, imaging modalities, or timepoints (e.g., baseline versus follow-up; pre- versus post-interventions). For instance, it has been used to assess differences between rest versus music listening tasks (Faber et al., 2023) and to examine longitudinal changes in brain data, in which experimental conditions correspond to different timepoints (L. Rokos et al., 2025; Samson et al., 2022).

A second option subtracts the grand condition mean (i.e., the average value of a given condition across all groups or participants) from the condition means within each group. This boosts group differences by controlling for condition main effects.

A third approach removes the overall grand mean (i.e., the average over the entire data set) from all subjects. This approach allows simultaneous exploration of group effects, condition effects, and their interactions, providing a comprehensive view of the data. For example, it has been used to explore both developmental changes and sex differences (Cragg et al., 2011), as well as differences between age-groups across visual task conditions (Grady et al., 2010).

The fourth option subtracts both the condition and group means to assess group-by-condition interactions only.

For behavioural PLS, a correlation matrix ($R$) is computed between $X$ and $Y$ across all subjects within condition and group. Multiblock PLS reconstructs and concatenates cross-block matrices for each block pair before decomposition (e.g., a mean-centered task block and a brain-behaviour correlation block). The “bscan” option in multiblock PLS allows users to specify the conditions that have corresponding behaviour, for example, where there may be reaction time or accuracy measures for a subset of conditions.

For contrast task PLS, the $X$ matrix is centered and normalized (i.e., each column has a mean of zero and the sum of its squared elements equals one). The same preprocessing is applied to the task block in contrast multiblock PLS. In contrast behavioural PLS, as well as the behavioural block of contrast multiblock PLS, the $R$ matrix is computed identically to the standard behavioural PLS version (i.e., the correlation between $X$ and $Y$ across all subjects). The transposed contrast matrix is multiplied by the data matrix $X$ or $R$, producing the data expressed in terms of each contrast. The contrast-projected data are then used to derive the singular values and singular vectors.

### 3.2.3 Singular Value Decomposition

As described in Section 2, the SVD is performed on the reconstructed matrix to extract latent variables (LVs). Each LV consists of left ($U$) and right ($V$) singular vectors representing the brain and design/behavioural saliences (singular vector weights), respectively, and the singular value ($S$), which are the covariance between each vector in $U$ and $V$. The LVs are mutually orthogonal and ordered by the amount of covariance they explain in the data.

Design or behavioural scores are computed by multiplying each subject’s experimental or behavioural data by the design/behavioural salience vector ($V$), reflecting how strongly the subject expresses the pattern captured by the LV. Brain scores are computed similarly by multiplying each subject’s brain data (i.e., the rows of the data matrix) by the corresponding brain salience vector ($U$). The brain scores indicate how strongly a subject expresses the associated brain pattern captured by the LV.

### 3.2.4 Permutation Testing

Permutation testing is used for null hypothesis testing of each LV. The approach involves randomly reordering the rows of the data matrix (resampling without replacement), breaking the original correspondence between observations.

Permutation testing for Task PLS involves first shuffling conditions within subjects (i.e., permuting the order of conditions) and then permuting group labels across subjects. This approach allows for the evaluation of both condition and group effects. For behavioural PLS, permutation testing randomly shuffles the rows of the behavioural data ($Y$) across subjects, disrupting the correspondence between brain and behavioural measures while preserving the structure of the brain data. In multiblock PLS, permutation testing is applied separately to each block, according to whether it encodes the task-related or brain-behaviour information.

Notably, resampling can introduce changes in the order of LVs (i.e., axis rotations) or changes in the signs of the saliences (i.e., reflections). A Procrustes rotation is often applied during permutation testing in neuroimaging PLS analyses to align original and permuted LVs (see McIntosh & Lobaugh, 2004). This approach has been found to inflate the significance of early LVs, whereas unrotated tests can be overly liberal for large samples (Danyluik et al., 2025). The findings highlighted the value of complementary metrics, such as LV strength and stability, for more accurately assessing whether an effect is meaningful. With consideration of these results, the *plspy* implementation does not apply a Procrustes rotation but offers tests of reproducibility (Section 3.2.6) and handles potential reflections of LVs in permutation and bootstrap resamples (Section 3.2.5) by evaluating resampled solutions with respect to the original LV coordinate system (singular vector space).

For each permutation, the resampled data matrix ($M_{perm}$) is projected on the singular vector from the original solution ($V_{orig}$), and the corresponding singular values ($S_{perm}$) are computed:

$$14)\ US_{perm} = M_{perm}^{t} * V_{orig}$$

$$15)\ S_{perm,j} = \sqrt{\sum_{i}(US_{perm,ij})^2}$$

where $i$ is the row index, and $j$ is the column (LV) index and $US_{perm}$ is the singular vector $U_{perm}$ rescaled by $S_{perm}$.

The observed singular values from the original SVD are then compared against the null distribution. The $p$-value for each LV reflects the proportion of permuted singular values greater than or equal to the original value.

The *plspy* package also includes a step-down permutation test alternative that has been previously introduced (Nakua et al., 2024). Instead of assessing each LV individually, the step-down approach evaluates whether the combined covariance explained by the remaining set of LVs (e.g., LV2 through LV*N*) exceeds what would be expected by chance (akin to Wilks’ lambda). Importantly, the method helps resolve situations where a later LV appears significant while an earlier LV does not, as a later LV is only considered meaningful if the entire block of subsequent components is significant.

### 3.2.5 Bootstrap Resampling

Bootstrap resampling can be performed to assess the reliability of individual features (e.g., brain regions or behavioural variables). Subjects are resampled with replacement within each condition and group. Rather than recomputing the SVD, for each bootstrap resample, the resampled data matrix ($M_{boot}$) is projected onto the singular vectors from the original solution ($U_{orig}$, $V_{orig}$):

$$16)\ VS_{boot} = M_{boot}^{t} * U_{orig}$$

$$17)\ US_{boot} = M_{boot}^{t} * V_{orig}$$

Where $VS_{boot}$ and $US_{boot}$ are the left and right singular vectors rescaled by $S_{boot}$ (i.e., not unit length). This yields bootstrap distributions for the saliences (scaled by their singular values), as well as for the brain scores (task PLS) or brain-behaviour correlations (behavioural PLS). For small groups ($n \leq 8$, single-condition designs), all distinct resamples are enumerated, and the number of bootstrap samples is limited to this theoretical maximum.

The standard deviation of each salience's bootstrap distribution provides its standard error. A bootstrap ratio (BSR) is computed by dividing the original salience by this standard error. BSRs can be interpreted like *z*-scores, where absolute values greater than 2 (~1.96, the 95% bound of a unit normal distribution), for example, indicate that the salience is reliable. Confidence intervals are computed for the brain scores (task PLS) or brain-behaviour correlations (behavioural PLS) using a normal approximation: the original value ± $z$ times the standard deviation of the corresponding bootstrap distribution (e.g., $z = 1.96$ for a 95% interval). Effects whose confidence intervals exclude zero at the specified confidence level are considered reliable (McIntosh & Lobaugh, 2004).

### 3.2.6 Split-half Resampling

There are two split-half resampling options for assessing reproducibility. Previous research has implemented these approaches (Nakua et al., 2024; Neudorf et al., 2024; L. Rokos et al., 2025) to evaluate the stability of results across random halves of a data set.

**Train-test**: This assessment focuses on the reliability of the magnitude of the relation between $X$ and $Y$ matrices, as captured by the singular value from the decomposition in equations 6 and 9. For the “*train-test*” approach, the decomposition is performed on the cross-block matrix from half the original sample. The singular vectors from that decomposition are applied to the cross-block matrix, $M$, computed from the second half, to derive their corresponding singular values. The assessment tests whether the same LV pattern can produce as strong a relation as indicated by the derived singular value as in the original sample.

Specifically, this is done by rearranging the terms in equations 6 and 9 as follows:

$$18)\ M_{train} = U_{train} * S_{train} * V_{train}^{t}$$

Where the subscript ‘*train’* indicates the data from a random sample from half the observations in $X$ and $Y$. To get $S_{test}$ from the derived singular vectors from the train data:

$$19)\ S_{test} = U_{train}^{t} * M_{test} * V_{train}$$

Where subscript “test” indicates data from the remaining half of the total sample (i.e., $M_{test}$). The diagonal of $S_{test}$ serves as the assessment of the strength of the relationship between $X$ and $Y$ in a test sample using the pattern of singular vector weights from the training sample. Unlike singular values obtained directly from a singular value decomposition, the $S_{test}$ values may be negative when the effects in $M_{test}$ are weak or unreliable.

The test-train resampling is performed numerous times to produce a distribution of test singular values. The mean of the distribution of the test singular values and the standard deviation is calculated, and the ratio computed is akin to a *z*-transform. The *z*-test here is used as a heuristic, where the *z*-score would be higher if the distribution was narrow, indicating reproducibility of the mean singular value is good.

**LV Reproducibility**: The second level of reproducibility uses the same split-half resampling but calculates the similarity of singular vectors derived from each split-half.

Specifically, if $M1$ is the cross-block matrix for a random selection of half the original sample and $M2$ is the cross-block matrix for the second half, then an SVD of each of the matrices yields:

20) $M1 = U_1 * S_1 * V_1^t$

And

21) $M2 = U_2 * S_2 * V_2^t$

The similarity of the singular vectors is computed as dot-products:

22) $U_{repro} = U_1^t * U_2$

And

23) $V_{repro} = V_1^t * V_2$

Because singular vectors are unit length, the dot-product is the cosine similarity matrix. The absolute value for the cosines is used to control for arbitrary sign changes in the singular vectors during resampling.

As with the train-test singular value estimates, the split-half resampling is conducted multiple times and the mean $U_{repro}$ and $V_{repro}$ distributions converted to a *z*-score are interpreted the same as for the distribution of singular values in the train-test procedure described above.

The use of the *z*-score test for reproducibility is also validated by performing the assessment on a null distribution generated using permutation resampling as described above. This gives an estimate of the expected values in the case of a null effect. Note this is not necessarily zero given the likely non-Gaussian distributions of the metrics.

### 3.3 Visualization of Results

Lastly, *plspy* includes a visualization module that enables users to visualize key outputs from analyses. Figure 4 presents example plots, demonstrating the module’s ability to convey complex analysis results in an accessible and interpretable format. For example, the module provides plots of observed singular values (Figure 4A) and the associated *p*-values from permutation testing, allowing assessment of the strength and significance of latent variables.

The Design Latent Variables plot for task PLS (Figure 4B) displays the elements of $V$ (i.e., the design salience weights), allowing visualization and interpretation of experimental condition or task effects. The task PLS brain scores can also be plotted as the mean score for each condition, with confidence intervals from bootstrapping (Figure 4C) to evaluate the reliability of the latent variable patterns. The Design Scores plot (Figure 4D) illustrates the contribution of each subject to a given latent variable, allowing users to assess the variability of effects across subjects.

Behaviour Latent Variables and Correlation plots highlight relationships between brain measures and behavioural data. Correlation values between brain scores and behaviour data can be plotted, along with confidence intervals when bootstrap testing is performed (Figure 4E). The Brain Scores versus Behaviour plots further depict these associations across subjects for each condition, group, and latent variable (Figure 4F).

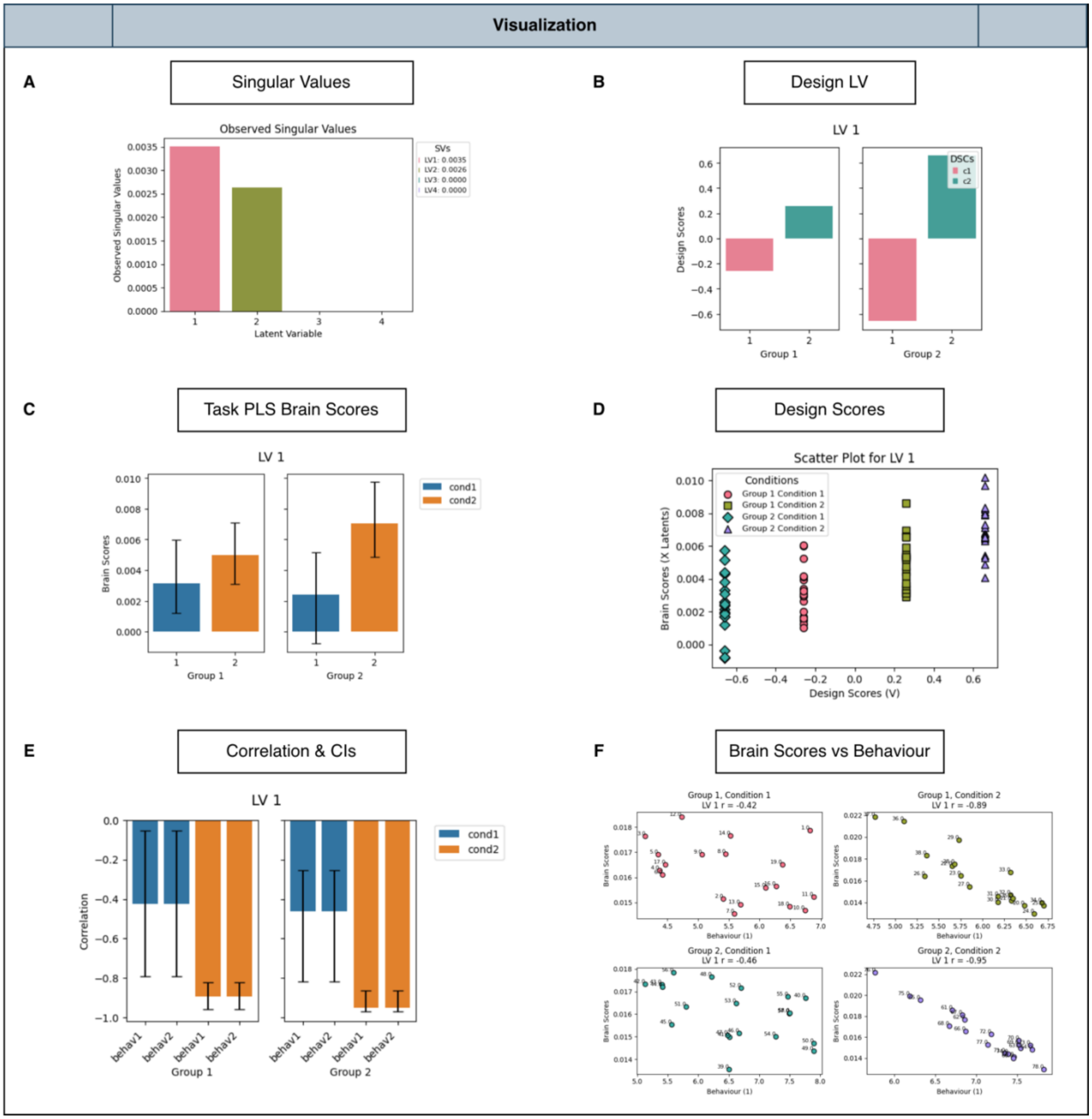

**Figure 4.** Visualization Module Example Plots. Examples of plots available through the visualization module, including (A) singular values, (B) design latent variables, (C) brain scores with bootstrap confidence intervals, (D) design scores, (E) brain-behaviour correlations with bootstrap confidence intervals, and (F) brain scores versus behavioural measures across subjects, conditions, and groups. behav = behaviour, CI = confidence interval, cond = condition, DSCs = design scores, LV = latent variable, SVs = singular values.

## 3.4 Github Repository & Documentation

The full source code for *plspy* is openly available on GitHub at https://github.com/McIntosh-Lab/plspy. Comprehensive documentation is provided at https://plspy.readthedocs.io/en/latest/.

### 3.4.1 Dependencies

*plspy* is implemented in Python and relies on standard scientific computing libraries such as *NumPy* (C. R. Harris et al., 2020), *SciPy* (Virtanen et al., 2020), *nibabel* (Markiewicz et al., 2026), *matplotlib* (Hunter, 2007), *pandas* (The pandas development team, 2026)*, seaborn* (Waskom, 2021) and *nilearn* (Nilearn contributors et al., 2026). A complete list of dependencies is provided in the requirements.txt file for streamlined setup of the environment.

### 3.4.2 Usage & Accessibility

The package is freely available by cloning the GitHub repository directly. The documentation includes step-by-step instructions that guide users through installation and analyses. To support hands-on learning, simulated data (described in Section 4) is shared openly on Zenodo (https://doi.org/10.5281/zenodo.24464600) and the repository includes code demonstrating common usage.

# 4. Example Implementation with Simulated Data

We analyzed a synthetic data set to illustrate the application of our Python implementation of behavioural PLS. We further demonstrate that the statistical significance assessed by null hypothesis testing does not guarantee reproducibility of the results, even with large sample sizes.

## 4.1 Simulated Data

We used the SIMREL approach (Sæbø et al., 2015) to generate an example data set with a known underlying structure (Table 1). We used R version 4.5.1. The data set comprised an $X$ block with 50 indicators (representing brain measures) and a $Y$ block with 4 indicators (representing behavioural measures), simulated for 10,000 rows (representing participants). This approximates the current applications of CCA and PLS to data from Big Data, such as neuroimaging, where a large collection of regions of interest or, in some cases, entire images are used in one data block. Because neuroimaging data have inherent correlations, the data are usually lower-dimensional than the number of indicators (e.g., regions of interest or voxels). This would also mean the $X$ block would have high correlations between indicators.

The SIMREL data were generated such that $X$ and $Y$ blocks were related to three significant dimensions. For the first dimension, 15 $X$ and two $Y$ variables were the dominant contributors. On the second, a different set of 10 $X$ variables and one $Y$ variable were dominant. For the third dimension, two $X$ and one other $Y$ variable were the dominant contributors. The population $R^2$ value for the three dimensions was 0.2, 0.1, and 0.002, respectively. SIMREL also specifies the components in $X$ related to $Y$. We indicated that the first and second components were dominant for the first cross-block dimension, components 3, 4, and 6 for the second cross-block dimension and component 5 for the third cross-block.

**Table 1.** SIMREL parameters in R (# indicates comments).

```
> simrel(
   +  n = 10000,             #number of observations
   +  p = 50,                #number of predictors (X)
   +  q = c(15,10,2),        #number of relevant predictors per cross-block component
   +  relpos = list(c(1, 2), c(3,4,6), c(5)),  #X PC’s relevant to prediction of Y
   +  gamma = 0.1,                     #decline factor of eigenvalues for X
   +  m = 4,                           #number of responses (Y)
   +  ypos = list(c(1,3), c(2), c(4)), #relative position of Y on cross-block
      component
   +
   +  eta = 0,                 #decay factor of eigenvalues for Y
   +  R2 = c(0.2, 0.1, 0.002), #population R-squared for cross-block components
   +  type = 'multivariate'    #type of distributions
)
```

## 4.2 Example Analysis

We performed a behavioural PLS with the simulated data set described above (Section 4.1) formatted as a single group and single condition. Statistical significance of the latent variables was evaluated using 2,000 permutation tests of the singular values. The reliability of the saliences was assessed via 2,000 bootstrap resamples, generating bootstrap ratios (BSRs) for each brain feature and 95% confidence intervals for each behavioural measure. We further examined the reproducibility of the results using 2,000 split-half resamples, applied with both train–test and LV reproducibility split-half approaches. The split-half resampling was also performed on generated null distributions.

Latent variables were considered significant if their permutation-derived $p$-values were below 0.05. Brain features with $|BSR| \geq 2.0$ were interpreted as reliable contributors to the identified multivariate patterns (Figure 5). For reproducibility tests, the $z$-scores and respective null $z$-scores were computed and compared for each LV.

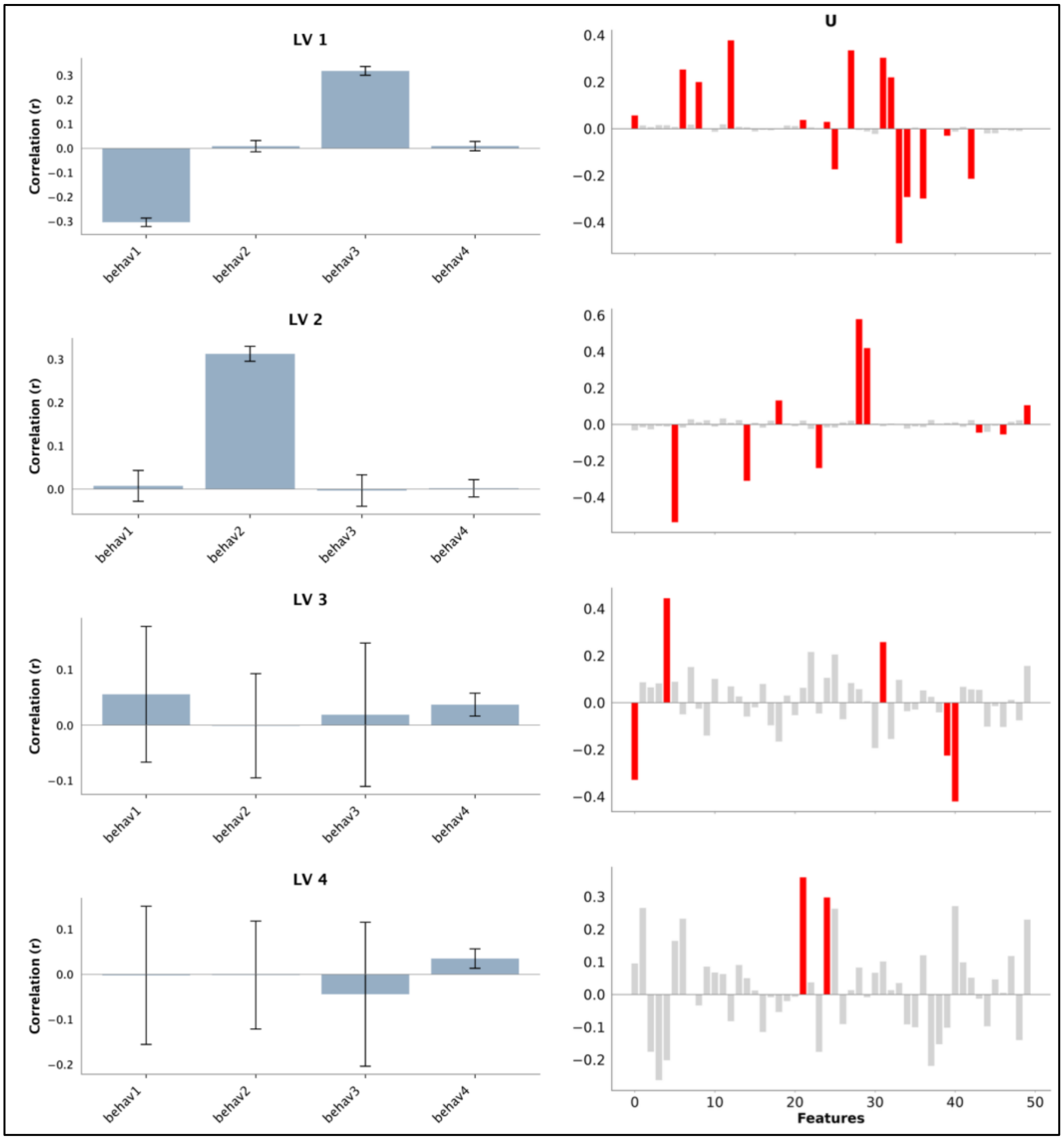

**Figure 5.** Behavioural PLS Results Using the SIMREL Data. Correlations between brain scores and each behavioural measure across latent variables (left). Effects whose confidence intervals exclude zero are considered reliable. Corresponding brain saliences (U), illustrating the contribution of each brain feature to each latent variable (right). Bars shaded red indicate stable weights where the bootstrap ratios exceed ±2**.** behav = behaviour, cond = condition, LV = latent variable, U = singular vector.

**Table 2.** Singular values, permutation probability values, and reproducibility metrics for each Latent Variable (LV) in the SIMREL data set.

| | Singular Value & $p$-value | Step-down $p$-value | Split-half $z$-scores ($U,V$) | Split-half null $z$-scores ($U,V$) | Split-half test train $z$-scores | Split-half test train null $z$-scores |
|---|---|---|---|---|---|---|
| LV1 | 0.79, $p < 0.001$ | $p < 0.001$ | 175.79, 206.87 | 1.41, 1.58 | 45.07 | -0.012 |
| LV2 | 0.45, $p < 0.001$ | $p < 0.001$ | 71.69, 163.07 | 1.38, 1.62 | 29.96 | 0.023 |
| LV3 | 0.09, $p = 0.02$ | $p = 0.08$ | 1.86, 2.55 | 1.33, 1.57 | 1.42 | -0.032 |
| LV4 | 0.07, $p = 0.56$ | $p = 0.56$ | 1.38, 2.55 | 1.35, 1.61 | 0.99 | 0.025 |

The reproducibility assessment reinforced the observation that reproducibility and reliability assessments are essential complements for null hypothesis testing (Table 2). For both the singular values and singular vectors, two LVs were suggested to be reproducible with very large $z$-scores. At the same time, the last two had low $z$-scores, suggesting poorer reproducibility. Notably, the third LV was identified to be statistically significant under the standard permutation test but was neither reproducible nor significant under the step-down permutation procedure, underscoring the importance of evaluating stability alongside statistical significance.

## 5. Discussion

We present a Python implementation of Partial Least Squares (PLS) analysis. Alongside an overview of the different PLS analysis options, we describe the software architecture and available resources designed to improve accessibility. We further demonstrate an example analysis using simulated data, which includes assessment of permutation testing, bootstrapping, and split-half resampling. Importantly, we highlight the need to complement null hypothesis testing with assessments of reliability and reproducibility.

Previous implementations of PLS in MATLAB have supported analyses of a wide range of neuroimaging applications, including functional MRI (e.g., Burzynska et al., 2013; McIntosh et al., 2004), structural MRI (e.g., Zeighami et al., 2019), electroencephalography (e.g., Cragg et al., 2011; Johnston et al., 2022; A. Rokos et al., 2021), and magnetoencephalography (e.g., Kozhemiako et al., 2022; McIntosh et al., 2014). The toolbox has provided the foundation for much of the early work applying multivariate analytic techniques in neuroscience and has become well-established in the field. However, reliance on MATLAB introduces several limitations. As commercial software, it restricts accessibility for researchers without licenses and creates barriers to reproducibility across labs and institutions. Integration with other open-source neuroimaging tools and workflows that are increasingly developed in Python is also more challenging for MATLAB implementations. Furthermore, distribution and long-term maintenance of MATLAB-based toolboxes are less aligned with current open science practices that emphasize open-source, community-driven development. These constraints limit the scalability, interoperability, and accessibility of PLS implementations in MATLAB, underscoring the advantages of a Python-based solution.

Our Python implementation addresses these gaps by providing an open, extensible, and user-friendly platform that integrates naturally with widely used scientific libraries and lowers barriers for adoption across the community. The package was designed to align with the open science FAIR principles for software (Katz et al., 2021; Lamprecht et al., 2020). FAIR practices are increasingly recognized as essential for rigorous, transparent science (Martone, 2024), ensuring that analyses can be reliably shared, reproduced, and built upon by other researchers. As an open-source tool, *plspy* is freely accessible and supports extensions for new data types or workflows. In addition, built-in permutation testing, bootstrapping, and a novel split-half resampling option facilitate the assessment of significance, reliability, and reproducibility, thereby encouraging the broader adoption of these rigorous statistical checks.

Indeed, we demonstrated that null hypothesis testing needs to be complemented with assessments of reliability and reproducibility. While statistical significance and reliability overlap, they are not redundant. Reliability is essential for interpreting the stability of parameter estimates, even in the absence of significance. In early PLS work, bootstrap estimation of standard errors was used to show situations where data were significant but not reliable and the converse where non-significant data were reliable (McIntosh & Lobaugh, 2004). This latter case is particularly salient when a parameter estimate is extremely low, but reliably so. This can be further extended to evaluations of stable zeros, where a parameter estimate of zero that is reliable would signal the absence of an effect, while a zero parameter with high variance would suggest noisy data. Reproducibility is similarly vital, especially in large samples where null hypothesis testing can be somewhat indiscriminate, assigning significance to trivial effects. In the SIMREL data, we observed both directions of this dissociation: LVs with small $p$-values whose singular vectors or singular values failed to reproduce across resampling (e.g., SIMREL LV 3), and, in the null and weak-effect simulations, cases where a lack of significance coincided with modestly stable, non-trivial patterns. This tension is not unique to multivariate tests: it echoes a broader concern in the statistical and neuroimaging literature that null-hypothesis significance testing, particularly at the large sample sizes now common in population neuroimaging, can certify effects that are real in the narrow sense of exceeding a permutation or parametric null while remaining unreliable in the sense that matters for interpretation and replication (Goodman & Greenland, 2007; Lash, 2017; Marek et al., 2022; Poldrack et al., 2017; Spisak et al., 2023).

Given that our resampling-based diagnostics answer distinct questions about an LV rather than redundant estimates of the same one, we suggest they are best interpreted jointly, as a profile of convergent evidence. Tables 3 and 4 operationalize this as a simple classification scheme, cross-tabulating the permutation results against the two reproducibility metrics to identify which claims about a given LV are supported by the data. By examining both, the user can get a better grasp of what inferences the results will support and where there remains uncertainty (Nakua et al., 2024; Rasmussen et al., 2012; Strother et al., 2002).

**Table 3.** Reliability metric thresholds.

| Metric | Weak | Moderate | Strong |
| --- | --- | --- | --- |
| Permutation $p$ ($S$) | $p \geq 0.05$ | — | $p < 0.05$ |
| Split-half cosine z ($U$, $V$) | $z < 2$ | $2 \leq z < 5$ | $z \geq 5$ |
| Train-test $z$ ($S$) | $z < 2$ | $2 \leq z < 5$ | $z \geq 5$ |
| Bootstrap CI on weights | CI excludes 0 for <50% of loading variables | 50–80% | >80% excludes 0 |

*Note: $z = 2$ approximates a two-tailed heuristic floor; $z = 5$ is a stand-in for “an order of magnitude past the null ceiling”. Both thresholds should be tuned to the empirical null distribution from the data set's own permutation/resampling runs rather than applied as fixed universal cutoffs. CI = confidence interval.*

**Table 4.** Convergent validity profile for PLS latent variables.

| Permutation | Split-half $U/V$ | Train-test $S$ | Interpretation | Licensed Claim |
| --- | --- | --- | --- | --- |
| Sig | Strong | Strong | Fully robust | Pattern and magnitude both replicate; safe for prediction and substantive interpretation of weights |
| Sig | Strong | Weak/Moderate | Pattern-stable, magnitude-unstable | The shape of the relationship is real and reproducible; effect size is sample-dependent — cannot claim it will replicate at the same strength elsewhere |
| Sig | Weak | Strong | Suspect — check for artifact | Rare combination; often signals a computation issue (e.g., train/test contamination) rather than a real effect. Data quality should be checked |
| Sig | Weak | Weak | Large-N triviality | Statistically “real” but structurally unstable — classic large-$N$ trivial-effect pattern. Report the $p$-value but flag as non-generalizable |
| Not sig | Strong | Strong | Reliable near-null | A stable, weak, real relationship that permutation is underpowered to catch at this $N$. Worth reporting as a “stable zero/small effect,” distinct from noise |
| Not sig | Weak | Weak | True null | No evidence of structure |
| Not sig | Strong or Weak (discordant) | Weak or Strong (discordant) | Ambiguous — needs larger N or more resamples | Report as inconclusive |

**Reporting convention**: For each LV, the user can report a compact tag for the metric along with the values, e.g.: “LV2: $p < 0.001$, split-half $z = 8.2/7.9$ (X/Y), train-test $z = 1.3$, suggestive of LV pattern-stability but magnitude-unstable.” The step-down test can be used to determine how many LVs are interpreted.

We emphasize that this rubric is a heuristic overlay, not a formal joint hypothesis test. The metrics are not independent (train-test $z$ is partly a function of the same U/V that split-half is evaluating), so the profile is a descriptive aid for judgment, not a $p$-value replacement. Instead, the rubric provides a structured way to report convergence/divergence across reliability criteria and guide interpretation. The thresholds separating “weak”, “moderate”, and “strong” reliability are likewise not universal constants; we anchored them to the empirical null distributions obtained from our own permutation and resampling runs, and we recommend that other applications of this framework calibrate thresholds against their own null distributions rather than adopt the cutoffs used here directly. Used this way, the profile in Table 4 is intended to make explicit what an LV's $p$-value alone cannot: which of significance, pattern stability, magnitude generalization, and local parameter precision have actually been demonstrated, and, by extension, which substantive or predictive claims about that LV the data can support.

## Concluding Statement

Our Python implementation of PLS provides built-in tools designed to support and encourage rigorous evaluation of significance, reliability, and reproducibility across studies. Ultimately, *plspy* offers an open and interoperable platform aimed at enabling more accessible, reproducible, and robust research.

## Declaration of the use of AI

Claude Sonnet Version 5 was used to check spelling and grammar, and to generate parts of the paper’s text. All content was verified for accuracy.

## Data and Code Availability

The software package is available via Github repository (https://github.com/McIntosh-Lab/plspy). The data are available via Zenodo (https://doi.org/10.5281/zenodo.24464600).

## Author Contributions

Leanne Rokos contributed to conceptualization, data curation, formal analysis, methodology, project administration, software, validation, visualization, writing—original draft preparation, writing—review and editing. Noah Frazier-Logue contributed to conceptualization, methodology, software, validation, writing—review and editing. Justin Wang contributed to formal analysis, software, validation, writing—review and editing. Kelly Shen contributed to conceptualization, funding acquisition, project administration, supervision, writing—review and editing. Anthony R. McIntosh contributed to conceptualization, data curation, funding acquisition, methodology, project administration, supervision, visualization, writing—original draft preparation, writing—review and editing.

## Funding

This work is supported by the Natural Sciences and Engineering Research Council of Canada Grant RGPIN-2024-05969 and Canadian Institutes of Health Research Grant PJT-204049.

## Declaration of Competing Interests

The authors declare no competing interests.